\documentclass[lettersize,journal]{IEEEtran}
\IEEEoverridecommandlockouts
\usepackage{cite}
\usepackage[tbtags]{amsmath}
\usepackage{amssymb,amsfonts}
\usepackage{algorithmic}
\usepackage{graphicx}
\usepackage{textcomp}
\usepackage{xcolor}
\usepackage{caption}
\usepackage{commath}
\usepackage{gensymb}
\usepackage{subcaption}
\usepackage{stfloats}

\def\BibTeX{{\rm B\kern-.05em{\sc i\kern-.025em b}\kern-.08em
    T\kern-.1667em\lower.7ex\hbox{E}\kern-.125emX}}

\newtheorem{theorem}{\textbf{Theorem}}

\newtheorem{corollary}{\textbf{Corollary}}

\begin{document}

\title{Correlated Rayleigh Fading Modeling and Evaluation of Near-Field XL-MIMO Systems}

\author{Mahmoud Zaher, and Emil Björnson, \IEEEmembership{Fellow, IEEE,}%
\thanks{Mahmoud Zaher, and Emil Björnson are with the Department of Communication Systems, KTH Royal Institute of Technology, 164 40 Stockholm, Sweden (e-mail: mahmoudz@kth.se; emilbjo@kth.se).}

\thanks{This paper is an extended version of the conference paper \cite{zaher2026correlated}. This work was supported by the SUCCESS grant from the Swedish Foundation for Strategic Research.}}

\maketitle

\begin{abstract}

Traditional wireless communication systems have predominantly operated in the far-field region of antenna arrays. However, the deployment of extremely large multiple-input multiple-output (XL-MIMO) arrays is expected to shift future wireless communication toward the radiative near-field, which may extend over distances of several hundred meters. This transition introduces new challenges and opportunities for improving wireless network capacity. One major challenge is the absence of stochastic channel models that accurately characterize the propagation environment and enable reliable statistical performance evaluation. This issue is particularly relevant at lower carrier frequencies, where modeling the near-field channel using only a small number of propagation paths may not adequately reflect realistic propagation conditions. To address this limitation, this paper develops a novel correlation-based stochastic near-field channel model. The proposed model characterizes key spatial properties of the channel by incorporating multiple scattering clusters across both the angular and distance domains, and accounting for spatially consistent correlated shadowing in accordance with 3GPP specifications. Closed-form expressions for the spatial correlation matrix of a uniform planar array are developed, offering extremely low computational complexity and enabling efficient large-scale system-level performance evaluation, which is essential for algorithm design and optimization in XL-MIMO systems. Moreover, a theoretical analysis of the effective degrees-of-freedom is devised, showcasing the performance limits of near-field communication over a fading channel.%
\end{abstract}


\vspace{-1em}\section{Introduction}

Extremely large multiple-input multiple-output (XL-MIMO) has emerged as a promising technology for sixth-generation (6G) wireless communication systems. Unlike conventional massive MIMO, the substantially larger aperture of XL-MIMO arrays introduces fundamentally different channel characteristics. In particular, when an XL-MIMO array is deployed at a base station (BS), user equipments (UEs) and scattering objects are more likely to reside within the radiative near-field region of the array rather than its far-field region \cite{lu2022communicating}. In the far-field regime, the propagation direction and channel gain are approximately the same across the antenna elements \cite{bjornson2020power}, leading to the commonly used uniform plane wave (UPW) approximation. However, this approximation may no longer provide an accurate representation of the propagation channel in the near-field regime, where the spatial variations across the large antenna aperture become significant. Consequently, conventional channel models and performance analyses based on the UPW assumption may fail to capture the basic propagation characteristics of XL-MIMO systems.

Several channel models have been developed to characterize wireless propagation across different communication distances. In \cite{lu2022communicating,liu2023near}, an overview is provided of the principal models, including the UPW model for far-field propagation, and the uniform spherical wave (USW) and non-uniform spherical wave (NUSW) models for characterizing near-field channels. Moreover, \cite{sun2025differentiate,wang2024tutorial} provide a summary of the communication distances marking the approximate boundaries where the different propagation models apply under various criteria. Furthermore, \cite{bjornson2021primer} establishes that distance-dependent near-field beamfocusing with a finite $3\,$dB beamdepth can be exploited when the communication distance is below $d_\mathrm{FA}/10$, where $d_\mathrm{FA}$ denotes the classical Fraunhofer, or Rayleigh, distance beyond which the near-field effects become negligible. The study in \cite{kosasih2024finite} investigates uniform planar arrays (UPAs) with several rectangular antenna configurations, while \cite{wang2025analytical} develops an analytical framework for characterizing the effective degrees of freedom (EDoF) of near-field channels for different array geometries. The work in \cite{bjornson2026experimental} provides experimental validation of near-field beamfocusing in a line-of-sight (LoS) UPA scenario. Despite their rigorous theoretical treatments, these studies predominantly focus on LoS propagation, which restricts their applicability to realistic propagation environments, particularly at lower carrier frequencies. To account for multipath propagation, \cite{chen2024non,xu2024joint} investigate near-field channel models comprising a limited number of scattered paths for uniform linear arrays (ULAs) and UPAs, respectively. Similarly, \cite{lu2023near} considers a mixed LoS/non-line-of-sight (NLoS) channel model between two arbitrarily positioned ULAs. A hybrid-field channel model that comprises both near-field and far-field scattered paths for ULAs is proposed in \cite{wei2022channel}.

XL-MIMO arrays possess the distinctive channel characteristic of uneven power distribution due to different pathloss and signal blockage at different parts of the array \cite{han2023toward,tian2025analytical}. A useful way to describe the non-uniform power distribution that arises in XL-MIMO arrays is through the concept of visibility regions (VRs) or visibility gains (VGs). In contrast to conventional MIMO systems, where a user is typically assumed to interact with the entire antenna array with approximately uniform channel statistics, the large physical aperture of an XL-MIMO array can cause different parts of the array to experience considerably different propagation conditions, leading to spatial non-stationarity. The corresponding variation in received power across the array can be characterized through VGs. Incorporating VRs or VGs into the channel model is therefore important to accurately characterize XL-MIMO systems. It can have significant effects when evaluating key performance metrics such as spatial correlation, effective degrees of freedom, beamforming gain, and achievable rates.
To this end, \cite{chen2024non,ali2019linear} study the effects of spatial non-stationarity on a ULA for a far-field channel model, whereas \cite{tang2025spatially} considers two ULAs in a near-field mm-wave channel setting with multiple scattered paths, and assigns a visibility indicator for each antenna element for each path. In addition, the spatial non-stationary property is exploited to develop a low-complexity partial zero-forcing (ZF) scheme in \cite{zhi2024performance}.

Contrary to the common perception that near-field propagation is primarily associated with high frequency bands, the Fraunhofer array distance, which distinguishes the near-field and far-field regions, can reach several hundred meters even in the sub-$6\,$GHz band. Actually, when the array aperture is specified as a multiple of the wavelength rather than being fixed in absolute dimensions, the Fraunhofer distance increases as the carrier frequency decreases \cite{lu2024tutorial}. At lower frequencies, wireless propagation is typically characterized by rich scattering environments in which specular components do not necessarily dominate. This motivates the development of correlation-based stochastic near-field channel models to accurately capture the underlying propagation characteristics. In this context, \cite{dong2022near} derives a closed-form expression for the near-field spatial correlation matrix of an XL-MIMO ULA based on the von Mises spatial scattering distribution and the generalized one-ring model. The work was later extended in \cite{dong2024characterizing} to incorporate a multi-ring scattering model, and semi-closed form expressions for the spatial correlation were derived. The authors of \cite{tian2025mid} further investigate near-field spatial correlation for ULAs in the presence of multiple scattering clusters at both the transmitter and receiver, incorporating von Mises scattering in the angular domain while neglecting the scattering distribution along the distance domain, with particular emphasis on mid-band frequencies.

Due to the large number of antennas in XL-MIMO systems, ULAs can become impractical because of their substantial physical footprint. For example, a $4000$-element ULA with half-wavelength antenna spacing at $3\,$GHz would require an aperture of $200\,$m. Moreover, the one-dimensional structure of ULAs limits their ability to efficiently exploit the available spatial degrees of freedom in practical deployments \cite{guo2025modeling}. On the other hand, UPAs distribute antenna elements along both the horizontal and vertical dimensions, enabling a substantially more compact array configuration and more effective utilization of the available spatial resources. To this end, \cite{guo2025modeling} considers a scenario with two UPAs and employs an approximation that disregards the distribution of scatterers in the distance domain. The paper provides an expression representing the spatial correlation as an infinite sum of Bessel functions utilizing the von Mises scattering distribution in the angular domain. In \cite{demir2024spatial}, a semi-closed-form single-integral expression for the spatial correlation matrix of a UPA is obtained by adopting a simplified spatial scattering function defined over a prescribed spatial domain.

The characterization of near-field spatial correlation for UPAs is considerably more challenging than for ULAs, typically involving complicated integral expressions and higher computational complexity. Consequently, analytical treatments of UPA-based near-field spatial correlation in XL-MIMO remain relatively limited, motivating the development of more general and computationally efficient analytical expressions.
In this regard, this work develops a correlation-based stochastic near-field channel model that accurately captures the key propagation characteristics encountered in practical near-field communication scenarios. More specifically, the proposed model reflects the distinctive features attributed to the large aperture size in XL-MIMO as described in \cite{gong2024near}, which are: (1) spherical wavefront which implies distance and angle dependence of the channel, (2) spatial non-stationarity, and (3) enlarged spatial DoF.
The paper seeks to establish a model that balances between physical realism and analytical tractability, offering closed-form expressions with low computational complexity that can be widely adopted for large-scale system-level performance analyses. The proposed framework is particularly relevant to lower-frequency bands, where wireless propagation is typically characterized by rich scattering environments. The main contributions are summarized as follows:\vspace{-0.1em}
\begin{itemize}
    \item We develop a correlation-based stochastic channel model that captures the distinctive characteristics of near-field multipath propagation in both the angular and distance domains. The model accommodates arbitrary rectangular UPA geometries, thereby providing flexibility for a broad range of XL-MIMO deployments. An integral expression for the spatial correlation matrix is devised for arbitrary distributions of scatterers based on the proposed model. Moreover, the model is extended to account for multiple scattering clusters and spatial non-stationarity, covering a wide range of practical propagation environments.

    \item We derive closed-form expressions for the spatial correlation matrix for specific distributions of scatterers in the angular and distance domains. In particular, we utilize an inverse power-law distribution of scatterers in the distance domain and a Gaussian distribution for the azimuth and elevation domains. The derived expressions offer ultra low-complexity computation of the large spatial correlation matrices in XL-MIMO, facilitating efficient large-scale performance evaluation, which is crucial for the design and optimization of XL-MIMO systems.

    \item We derive a closed-form analytical expression for the EDoF of the proposed near-field channel model, which describes the achievable MIMO diversity in a multipath fading channel. The results show a significant underestimation of the achievable performance when applying the far-field assumption to the correlation model in the near-field region.

    \item We provide extensive numerical evaluations that validate our theoretical developments and demonstrate the necessity of near-field spatial correlation modeling, where the baseline far-field assumption fails to provide a similar outcome. Moreover, the results show significant gains in modeling accuracy and computational complexity over the limited existing UPA-based channel models.
\end{itemize}

The rest of the paper is organized as follows: Section~\ref{sys_mod} presents the XL-MIMO system model. Section~\ref{channel_model} characterizes the distinct features of near-field XL-MIMO channels. In Section~\ref{sec_MSC}, an extension of the proposed near-field channel model to incorporate multiple scattering clusters is provided. Section~\ref{sec_EDof} analyzes the EDoF of the proposed near-field channel model. Section~\ref{results} presents numerical results, whereas the main conclusions are summarized in Section~\ref{conc}.

\textbf{Notations:} Lowercase and uppercase boldface letters denote column vectors and matrices, respectively. The symbols $(\cdot)^*$, $(\cdot)^T$, and $(\cdot)^H$ indicate conjugate, transpose, and conjugate transpose, respectively. $\mathbb{E}(\cdot)$, tr$(\cdot)$, $\norm{\cdot}_p$, and $\norm{\cdot}_F$ denote the expectation, trace, $l_p$ vector norm and Frobenius matrix norm, respectively. $\mathbf{I}_M$ represents the $M \times M$ identity matrix.

\vspace{-0.7em}\section{System Model}\label{sys_mod}

\begin{figure}
\centering
\setlength{\abovecaptionskip}{0.3cm plus 0pt minus 0pt}
\includegraphics[scale=0.5]{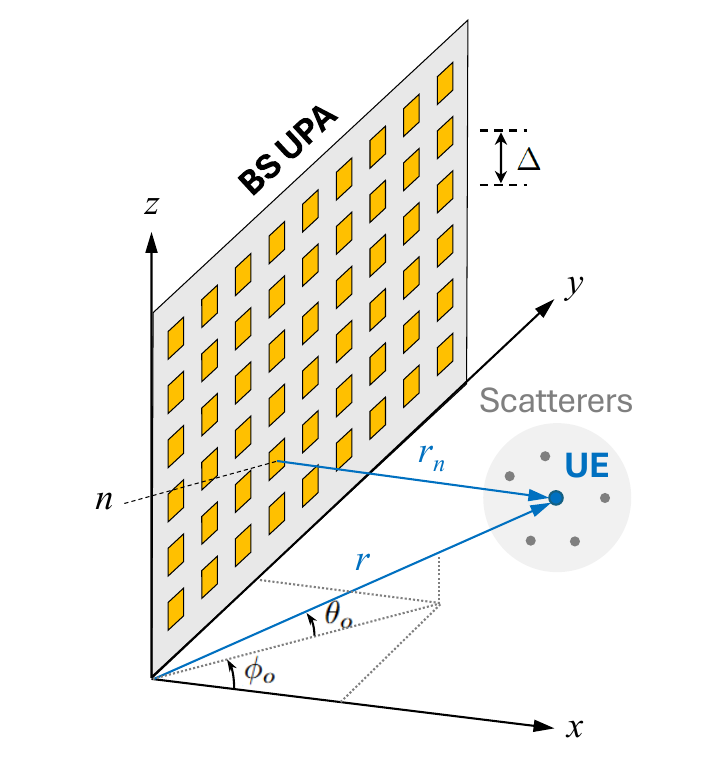}
\caption{Scenario geometry with the BS UPA on the yz-plane and a UE at an arbitrary position.}
\label{system_model}
\vspace{-1.2em}
\end{figure}

We consider an XL-MIMO base station (BS) equipped with an extremely large UPA consisting of $N_H$ antennas along the horizontal dimension and $N_V$ antennas along the vertical dimension, resulting in a total of $N = N_HN_V$ antennas. The antenna elements are assumed to be uniformly spaced, with an inter-element distance of $\Delta$ in both the horizontal and vertical directions.
The first antenna is positioned at the origin and serves as the reference point for defining the locations of all other antennas. The antennas are indexed row-wise. Accordingly, the horizontal and vertical indices of the $n^{th}$ antenna are defined as $i_n = \mathrm{mod}(n - 1, N_H)$ and $j_n = \lfloor(n - 1)/N_H\rfloor$, respectively, where $\mathrm{mod}(\cdot)$ denotes the modulus operation and $\lfloor\cdot\rfloor$ represents the floor operation. Without loss of generality, the UPA is assumed to be placed in the $yz$-plane. Under this configuration, the three-dimensional position of the $n^{th}$ antenna element can be expressed as $\mathbf{u}_n = [0, i_n\Delta, j_n\Delta]^T$. The XL-MIMO system configuration and antenna arrangement are illustrated in Fig.~\ref{system_model}.

\vspace{-0.7em}\subsection{Near-Field Array Response}

The Fraunhofer array distance, defined as $d_\mathrm{FA} = 2D^2/\lambda$, is adopted to represent the boundary between the radiative near-field and far-field regions, where $D = \sqrt{N_H^2 + N_V^2}\Delta$ denotes the effective aperture length of the UPA and $\lambda$ represents the wavelength. Following the definition of the uniform power distance $d_\mathrm{UP} = 2D$ introduced in \cite{bjornson2020power}, we assume that a single-antenna UE is located at a distance $r$ from the origin such that it falls within the radiative near-field in the uniform power region, i.e., $d_\mathrm{UP} \leq r \leq d_\mathrm{FA}$. Under this assumption, the UE operates in the USW region. The USW model is applicable to a wide range of practical near-field communication scenarios, since the uniform power distance is generally very close to the BS \cite{liu2023near}.

For a UE located at distance $r$ and characterized by the azimuth and elevation angles $\phi$ and $\theta$, respectively, the corresponding array response vector under the USW model is 
\begin{equation}
\mathbf{a}\left(r, \phi, \theta\right) = \left[e^{-j\frac{2\pi}{\lambda}(r_1-r)}, \hdots, e^{-j\frac{2\pi}{\lambda}(r_N-r)}\right]^T.
\label{array_response}
\end{equation}
Unlike the conventional far-field model, where the wavefront is characterized only by the azimuth and elevation angles that determine its direction of propagation, the spherical wavefront in the near-field additionally depends on the distance between the BS and the UE. In \eqref{array_response}, $r_n$ denotes the propagation distance between the UE and the $n^{th}$ antenna element of the UPA. Based on the antenna coordinates defined previously, this distance can be expressed as
\begin{align}
    r_n &= \Bigl(\left(r\cos(\theta)\cos(\phi) - 0\right)^2 + \left(r\cos(\theta)\sin(\phi) - i_n\Delta\right) \notag\\
    &\hspace{1em}+ \left(r\sin(\theta) - j_n\Delta\right)^2\Bigr)^{\frac{1}{2}} \notag\\
    &\hspace{-3pt}= r\biggl(1 - 2\Delta\frac{i_n\cos(\theta)\sin(\phi) + j_n\sin(\theta)}{r} + \Delta^2\frac{i_n^2 + j_n^2}{r^2}\biggr)^{\hspace{-2pt}\frac{1}{2}} \notag\\
    &\hspace{-3pt}\approx r - \Delta\left(i_n\cos(\theta)\sin(\phi) + j_n\sin(\theta)\right) + \Delta^2\frac{i_n^2 + j_n^2}{2r},
\end{align}
where the final expression is obtained using the first-order Taylor expansion $\sqrt{1+x}\approx1+\frac{1}{2}x$ for sufficiently small $x$. This approximation retains the quadratic distance-dependent term and is commonly referred to as the Fresnel approximation. The range over which the Fresnel approximation does not introduce significant phase errors is characterized by the Fresnel distance, given by $d_\mathrm{Fr} = 0.5(D^4/\lambda)^{1/3}$ \cite{stutzman2012antenna,selvan2017fraunhofer}.

By substituting the Fresnel approximation of $r_n$ into the array response in \eqref{array_response}, the $n^{th}$ element of the array response vector can be written as
\begin{equation}
    \mathrm{exp}\biggl({j\frac{2\pi}{\lambda}\Bigl[\Delta\left(i_n\cos(\theta)\sin(\phi) + j_n\sin(\theta)\right) - \Delta^2\frac{i_n^2 + j_n^2}{2r}\Bigr]}\biggr).
\end{equation}
The resulting USW model incorporates both the conventional direction-dependent phase term and the additional distance-dependent quadratic phase term. When the Fresnel approximation is applied to the USW model, the resulting representation is also sometimes referred to as the parabolic wave model \cite{lu2024tutorial}.

\vspace{-0.8em}\section{Characterization of XL-MIMO Channels}\label{channel_model}

While physical channel models, such as Green's function-based channel models, can accurately capture the underlying propagation characteristics, their high modeling and computational complexity often makes them less tractable for theoretical performance analysis. Analytical channel models, on the other hand, provide a more simplified representation of the channel while retaining its essential structural characteristics. In particular, correlation-based stochastic channel models offer a convenient framework for analyzing system performance and are therefore well suited for the design of transmission strategies and the evaluation of channel capacity \cite{tian2025mid}. In this work, we consider a narrow-band channel model in which each channel realization is assumed to be frequency-flat and quasi-static in time. Nevertheless, the proposed model can be directly applied to each subcarrier in a multicarrier system.

\vspace{-0.7em}\subsection{Spatial Scattering and Channel Correlation}

In a rich scattering NLoS environment, the channel coefficients can be represented as the superposition of a large number of independently (or sufficiently weakly dependent) scattered propagation paths that possess finite second-order moments. In this case, the central limit theorem implies that the real and imaginary parts of the channel coefficients approach a joint Gaussian distribution. When the scattering phases and amplitudes are independent, and the phases are independently and uniformly distributed over $[0,2\pi)$, the resulting complex channel coefficient has zero mean and is circularly symmetric. Accordingly, the aggregate NLoS channel can be modeled as a zero-mean complex Gaussian random variable. Extending this argument to the entire array yields a complex Gaussian channel vector, whose spatial dependence is characterized by its covariance matrix. The channel between the BS and a given UE is thus modeled as
$\mathbf{h} \sim \mathcal{N}_{\mathbb{C}}\left(\mathbf{0}, \mathbf{R}\right),$ where $\mathbf{R}$ denotes the spatial correlation matrix and fully describes the channel. Accounting for the array geometry and the spatial scattering function $f(r,\phi,\theta)$, which defines the distribution of scattering power over the propagation distance and angular dimensions, the correlation matrix is expressed as
\begin{equation}
\mathbf{R} = \mathbf{D}_\beta^{\frac{1}{2}} \mathbf{R}_\mathrm{ss} \mathbf{D}_\beta^{\frac{1}{2}},
\end{equation}
\begin{equation}
    \mathbf{R}_\mathrm{ss} = \int\limits_{-\infty}^{\infty}\int\limits_{-\infty}^{\infty}\int\limits_{-\infty}^{\infty} f\left(r, \phi, \theta\right)\mathbf{a}\left(r, \phi, \theta\right)\mathbf{a}^H\left(r, \phi, \theta\right)drd\phi d\theta,
\end{equation}
where $\mathbf{D}_\beta \in \mathbb{R}^{N \times N}$ is a diagonal matrix whose entries represent the average channel gains of the antenna elements and $\mathbf{R}_\mathrm{ss}$ is the normalized spatial correlation matrix due to small-scale fading.
In contrast to conventional far-field channel models, where the spatial scattering environment is typically described solely through the power angular spectrum, the near-field model also incorporates the distance of the scattering objects from the BS array. This additional distance dimension enables the correlation model to capture the spherical wavefront nature of near-field propagation more accurately.

\vspace{-0.7em}\subsection{Analytical Local Scattering Model}

We next specify particular scattering distributions to analytically derive closed-form expressions for the spatial correlation matrix. In the angular domain, we model the scattering components with Gaussian distributions centered at the nominal azimuth and elevation angles, denoted by $\phi_o$ and $\theta_o$, respectively. Specifically, the angular spreads in the two dimensions are modeled as $\phi_s \sim \mathcal{N}(0,\sigma_\phi^2)$ and $\theta_s \sim \mathcal{N}(0,\sigma_\theta^2)$, such that the azimuth and elevation angles are given by $\phi = \phi_o + \phi_s$ and $\theta = \theta_o + \theta_s$. The nominal angles $\phi_o$ and $\theta_o$ are determined from the scenario geometry based on the position of the UE relative to the origin at the BS array. The angular standard deviations (ASDs) $\sigma_\phi$ and $\sigma_\theta$ can be selected to describe the extent of the local scattering around the UE in a given scenario. This model provides a tractable statistical representation of directional scattering, in which the propagation energy is concentrated around the nominal scattering cluster direction while allowing for angular dispersion. Gaussian angular distributions have been widely considered in statistical wireless channel modeling, such as in \cite{demir2022is,stuber2002principles,bian2021general}. Other distributions, such as the von Mises and Laplacian distributions, have also been considered in the literature \cite{stuber2002principles,molisch2012wireless,tian2025mid}.

In addition, we model the scattering components in the distance domain as an independent inverse power-law distribution. This model reflects that scatterer contributions to the received signal decrease with distance because they experience greater pathloss. Accordingly, the probability density function (PDF) describing the distribution of multipath components with respect to their distance from the BS is defined as
\begin{equation}
    p(r) = C_\alpha r^{-\alpha},  \quad d_1 \leq r \leq d_2, \quad \alpha \geq 2,
\end{equation}
where $d_1$ and $d_2$ specify the distance interval around the UE over which the scattering contributions are considered non-negligible. The parameter $\alpha$ denotes the pathloss exponent associated with the propagation environment and $C_\alpha = \frac{\alpha - 1}{d_1^{1 - \alpha} - d_2^{1 - \alpha}}$ is the normalization factor.

Let $d_H^{nm} = \frac{2\pi}{\lambda}\Delta(i_n - i_m)$, $d_V^{nm} = \frac{2\pi}{\lambda}\Delta(j_n - j_m)$ and $d_N^{nm} = \frac{\pi}{\lambda}\Delta^2(i_n^2 + j_n^2 - i_m^2 - j_m^2)$, which capture the horizontal, vertical, and near-field distance-dependent phase differences between the $n^{th}$ and $m^{th}$ antenna elements, respectively. The element in the $n^{th}$ row and $m^{th}$ column of $\mathbf{R}_\mathrm{ss}$ can be expressed as
\begin{equation}
\begin{split}
    [\mathbf{R}_\mathrm{ss}]_{nm} &= C_\alpha\underbrace{\int\limits_{d_1}^{d_2}r^{-\alpha}e^{-j\frac{d_N^{nm}}{r}}dr}_{I_1^{nm}} \\
    &\hspace{-2em}\times\!\underbrace{\int\limits_{-\infty}^{\infty}\int\limits_{-\infty}^{\infty}\!p(\phi_s)p(\theta_s)e^{jd_H^{nm}\cos(\theta)\sin(\phi)}e^{jd_V^{nm}\sin(\theta)}d\phi_s d\theta_s}_{I_2^{nm}},
    \label{R_nm}
\end{split}
\end{equation}
where $p(\phi_s)$ and $p(\theta_s)$ denote the PDFs of the scattering components in the azimuth and elevation domains, respectively. The integral $I_1$ accounts for the distance distribution of scatterers, including the distance-dependent phase variation of near-field propagation, whereas $I_2$ captures the contribution of the angular scattering distribution. The distance-domain integral $I_1$ admits the following closed-form solution:
\begin{equation}
    I_1^{nm} = 
    \begin{cases}
    \textrm{For non-integer }\alpha: \\ \hspace{0.9em}\frac{\gamma(\alpha - 1, jd_N^{nm}/d_1) - \gamma(\alpha - 1, jd_N^{nm}/d_2)}{(jd_N^{nm})^{\alpha - 1}}, \\
    \textrm{For integer }\alpha: \\ \hspace{0.9em}\sum\limits_{q = 0}^{\alpha - 2}\frac{\left(\alpha - 2\right)!}{\left(jd_N^{nm}\right)^{\alpha - 1 - q}q!}\left(d_2^{-q}e^{-j\frac{d_N^{nm}}{d_2}} - d_1^{-q}e^{-j\frac{d_N^{nm}}{d_1}}\right)\hspace{-2pt},
    \end{cases}
    \label{I1}%
\end{equation}
where $\gamma(\cdot,\cdot)$ denotes the lower incomplete gamma function. The derivation is given in Appendix A.

To obtain a tractable expression for the angular-domain integral $I_2$, we assume that the angular spreads in both the azimuth and elevation domains are sufficiently small, and perform a second-order Taylor approximation of the phase term. Consequently, the angular integral admits the following approximate closed-form expression:
\begin{equation}
    I_2^{nm} \approx \frac{e^{jV_{nm}}}{\sqrt{B_{nm}}}e^{- \frac{A_{nm}}{2B_{nm}}},
    \label{I2}%
\end{equation}
where,
\begin{align}
    &V_{nm} = d_H^{nm}\cos(\theta_o)\sin(\phi_o) + d_V^{nm}\sin(\theta_o), \label{defs1}\\
    &W_{nm} = d_H^{nm}\cos(\theta_o)\cos(\phi_o),\\
    &X_{nm} = -d_H^{nm}\sin(\theta_o)\cos(\phi_o),\\
    &Y_{nm} = - d_H^{nm}\sin(\theta_o)\sin(\phi_o) + d_V^{nm}\cos(\theta_o),\\
    &Z_{nm} = -d_H^{nm}\cos(\theta_o)\sin(\phi_o), \label{defs2}\\
    &A_{nm} = W_{nm}^2\sigma_\phi^2\left(1 + jV_{nm}\sigma_\theta^2\right) + Y_{nm}^2\sigma_\theta^2\left(1 - jZ_{nm}\sigma_\phi^2\right) \notag\\
    &\hspace{2.1em} + 2jW_{nm}X_{nm}Y_{nm}\sigma_\phi^2\sigma_\theta^2, \\
    &B_{nm} = 1 - jZ_{nm}\sigma_\phi^2 + jV_{nm}\sigma_\theta^2 + \left(X_{nm}^2 + Z_{nm}V_{nm}\right)\hspace{-1pt}\sigma_\phi^2\sigma_\theta^2.
\end{align}
The detailed derivation is provided in Appendix B. These quantities compactly represent the dependence of the angular correlation coefficients on both the nominal azimuth and elevation angles, and the phase differences due to the horizontal and vertical element separation. Combining the closed-form distance-domain term $I_1$ with the approximate angular-domain term $I_2$ avoids the computationally impractical repeated numerical integration to calculate the correlation coefficients between all the elements of the XL-MIMO array.

\vspace{-0.7em}\subsection{Spatial Non-Stationarity}

The term spatial non-stationarity has been used in the literature \cite{tang2025spatially,ali2019linear,yuan2023spatial,han2023toward,tian2025analytical,zhi2024performance} to describe different propagation phenomena in XL-MIMO systems. One interpretation refers to the non-stationarity introduced by the second-order term $d_N^{nm}$ in the near-field channel model. Due to this term, the spatial correlation between two antenna elements is determined not only by their inter-element distance, but also by their absolute positions within the array. A second interpretation involves different VRs across the XL-MIMO array. In this case, different parts of the array may experience distinct large-scale propagation conditions, leading to variations in pathloss, shadowing, and the existence of a LoS component.

In this section, we focus on the latter definition and develop a sub-array-based empirical pathloss and correlated shadowing model. The objective is to capture the potential variations in large-scale fading across different parts of the XL-MIMO array. To this end, the array is divided into relatively small sub-arrays, within which the large-scale fading characteristics are well-approximated as constant. Recent measurement campaigns have demonstrated that the large-scale fading behavior of an XL-MIMO array can be accurately represented using such a sub-array-based approach, since the variation of large-scale fading over a sufficiently small sub-array is generally negligible \cite{yuan2023spatial,chen2024non,xu2024joint}. The sub-array-based formulation provides a practical compromise between modeling accuracy and computational complexity. In particular, the antennas belonging to the same sub-array can share a common large-scale fading coefficient, so that the corresponding pathloss and shadowing parameters need to be evaluated only once for each sub-array rather than individually for every antenna. This substantially reduces the number of large-scale fading parameters while still allowing the model to capture spatial variations across the XL-MIMO array.

Motivated by the shadowing model in the 3GPP standard \cite{3gpp38901}, we model the shadowing coefficients across different sub-arrays and UEs as jointly correlated Gaussian random variables. Specifically, the shadowing coefficient associated with sub-array $s$ and UE $j$ is denoted as $F_{sj} \sim \mathcal{N}(0,\sigma_\mathrm{sf}^2)$. The correlation between the shadowing coefficients corresponding to sub-arrays $s$ and $t$, and UEs $j$ and $k$ is expressed as
\begin{equation}
    \mathbb{E}\left\{F_{sj}F_{tk}\right\} = \sigma_\mathrm{sf}^2e^{-d_{st}/d_\mathrm{sub}}e^{-d_{jk}/d_\mathrm{UE}},
\end{equation}
where $d_{st}$ denotes the distance between the center points of sub-arrays $s$ and $t$, while $d_{jk}$ represents the distance between UEs $j$ and $k$. The parameters $d_\mathrm{sub}$ and $d_\mathrm{UE}$ are the corresponding shadow fading decorrelation distances in the sub-array and UE domains, respectively. These parameters determine how rapidly the shadow fading correlation decreases with spatial separation and can be adjusted to reflect the propagation characteristics of different deployment environments.

For the pathloss component, we adopt the 3GPP \cite{3gpp38901} urban macro (UMa) pathloss model for each sub-array.\footnote{Other pathloss models pertaining to a specific propagation environment can be adopted with no change to the analytical developments of this work.} Accordingly, the large-scale fading coefficient between sub-array $s$ and UE $j$ is given by
\begin{equation}
\beta_{sj} = -13.54 - 20 \textrm{log}_{10}\left(f_c\right) - 39.08 \textrm{log}_{10}\left(\frac{d_{sj}}{1\,\textrm{m}}\right) + F_{sj} \hspace{2pt}\textrm{dB},
\label{pathloss}
\end{equation}
where $f_c$ denotes the carrier frequency in GHz. Based on these sub-array-specific large-scale fading coefficients, the large-scale fading matrix for UE $j$ is constructed as
\begin{equation}
\mathbf{D}_\beta =
\textrm{diag}(\beta_{1j},\hdots,\beta_{Lj})
\otimes \mathbf{I}_{N_S},
\end{equation}
where $L$ denotes the number of sub-arrays and $N_S$ is the number of antennas in each sub-array. The Kronecker-product structure assigns the same large-scale fading coefficient $\beta_{sj}$ to all antennas belonging to sub-array $s$, thereby capturing the assumed locally constant large-scale fading behavior within each sub-array while allowing the fading characteristics to vary across different parts of the XL-MIMO array.

We would like to emphasize that the measurement results in \cite{yuan2023spatial} indicate that the NUSW model can characterize power variations across the array in LoS scenarios. However, in NLoS scenarios, the NUSW model is unable to reproduce the pronounced power variations among different antennas, which are primarily attributed to the fact that different parts of the XL-MIMO array can have different VRs (or blockage). Consequently, the proposed correlated shadowing model provides a natural way of representing these large-scale power variations, while preserving the spatial dependence of the fading characteristics across neighboring parts of the array.

\section{Extension to Multiple Scattering Clusters}\label{sec_MSC}

In a rich scattering environment, the propagation channel between the BS and UE may consist of contributions from multiple scattering clusters. Let $C$ denote the number of scattering clusters. The channel contribution associated with cluster $c$ is defined as $\mathbf{h}_{c} \sim \mathcal{N}_{\mathbb{C}}\bigl(\mathbf{0}, \mathbf{R}_c\bigr)$, where $\mathbf{R}_c = \mathbf{D}_c^{\frac{1}{2}}\mathbf{R}_{\mathrm{ss}, c}\mathbf{D}_c^{\frac{1}{2}}$ and $\mathbf{R}_{\mathrm{ss}, c}$ denotes the small-scale fading spatial correlation matrix associated with cluster $c$, while $\mathbf{D}_c$ is a diagonal matrix containing the corresponding large-scale fading coefficients. The overall channel is obtained by summing the contributions from all $C$ clusters, which can be expressed as
\begin{equation}
    \mathbf{h} = \sum_{c = 1}^C\mathbf{h}_c = \sum_{c = 1}^C\mathbf{D}_c^{\frac{1}{2}}\mathbf{R}_{\mathrm{ss}, c}^{\frac{1}{2}}\mathbf{g}_c,
\end{equation}
where $\mathbf{g}_c \sim \mathcal{N}_{\mathbb{C}}\left(\mathbf{0},\mathbf{I}_N\right)$. Without loss of generality, we assume that the scattering clusters consist of mutually exclusive and statistically independent scatterers. As a result, the cross-correlation terms between different clusters vanish, and the spatial correlation matrix of the overall channel is given by
\begin{equation}
    \mathbf{R} = \mathbb{E}\left\{\mathbf{h}\mathbf{h}^H\right\} = \sum_{c = 1}^C\mathbf{R}_c = \sum_{c = 1}^C\mathbf{D}_c^{\frac{1}{2}}\mathbf{R}_{\mathrm{ss}, c}\mathbf{D}_c^{\frac{1}{2}}.
\end{equation}

The 3GPP standard \cite{3gpp38901} characterizes the relative power contributions of different scattering clusters through normalized cluster powers. The normalized power of cluster $c$ is defined as
\begin{equation}
    \zeta_c = \frac{\zeta_c'}{\sum\limits_{j = 1}^C\zeta_j'}, \label{zeta_c}
\end{equation}
where $\zeta_c'$ can be determined according to the considered propagation environment. In conventionally-sized MIMO arrays, the cluster powers are often assumed to be identical across the array. However, due to the extremely large aperture of XL-MIMO arrays, different parts of the BS array may observe substantially different contributions from the same scattering cluster, which is sometimes referred to as cluster-dependent VGs \cite{liu2012cost}. This phenomenon arises because a scattering cluster may be visible to only part of the array or may contribute with different power levels to different sub-arrays.

To incorporate this spatial variation in cluster visibility, we define the cluster-power matrix
\begin{equation}
\mathbf{Z}_c \triangleq
\textrm{diag}\left(\zeta_{c,1},\hdots,\zeta_{c,L}\right) \otimes \mathbf{I}_{N_S},
\end{equation}
where $\zeta_{c,l}$ denotes the normalized power contribution of cluster $c$ observed by sub-array $l$, and $\sum_{c = 1}^C\zeta_{c,i} = 1, \forall i$.

Combining the cluster-dependent VGs with the previously defined large-scale fading matrix $\mathbf{D}_\beta$, the large-scale fading matrix associated with cluster $c$ is modeled as
\begin{equation}
    \mathbf{D}_c = \mathbf{Z}_c\mathbf{D}_\beta.
\end{equation}
This formulation enables the channel model to account for both sub-array-dependent large-scale fading and cluster-specific visibility variations across the XL-MIMO aperture.

\section{Analysis of Effective Degrees of Freedom}\label{sec_EDof}

In this section, we analyze the spatial diversity EDoF performance of the proposed analytical channel model with near-field correlated Rayleigh fading. The EDoF, also referred to as the diversity measure \cite{ivrlac2005diversity,yuan2023effects}, provides a compact characterization of the number of statistically significant spatial dimensions that the channel supports.
In particular, the EDoF attains its maximum when the available spatial power is distributed uniformly over the eigenmodes, whereas concentration of the channel power into a small number of dominant eigenmodes reduces the EDoF. In the case of XL-MIMO channels, the relatively large array dimension may result in many weak nonzero eigenmodes, but does not necessarily imply an equivalent number of usable spatial modes. Unlike the matrix rank, which only distinguishes between zero and nonzero eigenmodes, the EDoF accounts for the distribution of power among the eigenmodes. To this end, the EDoF provides a direct measure of the spatial richness of a fading channel, which can provide the basis for XL-MIMO system design.

The EDoF of a MIMO array $\Psi$ is defined as \cite{ivrlac2005diversity,yuan2023effects}
\begin{equation}
    \Psi = \left(\frac{\textrm{tr}\left(\mathbf{R}\right)}{\norm{\mathbf{R}}_F}\right)^{\!2} = \frac{\textrm{tr}\left(\mathbf{R}\right)^2}{\textrm{tr}\left(\mathbf{R}^2\right)}.
\end{equation}

The EDoF has the following properties:
\begin{itemize}
    \item $1 \leq \Psi \leq \textrm{rank}(\mathbf{R}) \leq N$.

    \item If the first $M$ eigenvalues of $\mathbf{R}$ are equal, and the remaining eigenvalues are zero (flat eigenvalue profile), i.e., $\lambda_1 = \lambda_2 = \cdots = \lambda_M > \lambda_{M+1} = \cdots = 0$. Then, $\Psi = M = \textrm{rank}(\mathbf{R})$, which is the maximum attainable value of the EDoF. If the eigenvalue profile is not flat, then $\Psi < M$, which can be interpreted as the number of dominant eigenvalues.
\end{itemize}

It is worth mentioning that the spatial diversity EDoF defined in this paper for a fading channel should not be confused with the multiplexing gain EDoF, which is commonly adopted for near-field LoS channel models, such as \cite{wang2025analytical,guo2025modeling,hussain2026analyzing}.

\subsection{Single Scattering Cluster}

For the proposed local scattering analytical model, the EDoF can be evaluated from the derived closed-form expression of the spatial correlation matrix as given in Theorem \ref{theo1}.

\begin{theorem}\label{theo1}
Let $\beta_n$ denote the large-scale fading coefficient associated with antenna $n$. The closed-form expression for the EDoF under the proposed single-cluster near-field correlated Rayleigh fading channel model is given by
\begin{equation}
    \Psi_\mathrm{S} = \frac{\left(\sum\limits_{n = 1}^N\beta_n\right)^{\!2}}{\sum\limits_{n = 1}^N\beta_n^2 + 2C_\alpha^2\sum\limits_{n = 2}^N\sum\limits_{k = 1}^{n-1}\frac{\beta_n\beta_k\Xi_{nk}}{|B_{nk}|}e^{-\Re\left(\frac{A_{nk}}{B_{nk}}\right)}}.
    \label{EDOF}
\end{equation}
where $\Xi_{nk}$ is given in \eqref{xi_int_alpha}, \eqref{xi_non-int_alpha} for integer and non-integer $\alpha$, respectively.
\end{theorem}
\begin{IEEEproof}
    The proof is given in Appendix C.
\end{IEEEproof}

The resulting analytical expression provides a means of quantifying the impact of near-field propagation, and provides insights on the effect of the different physical and statistical channel parameters on the effective spatial dimensionality of XL-MIMO channels.

\subsection{Multiple Scattering Clusters}

When multiple scattering clusters are present between the BS and the UE, the cluster- and sub-array-dependent VGs redistribute the total received power among clusters/sub-arrays, but do not change the total average channel power.
Consequently, the EDoF for the proposed channel model with multiple scattering clusters is given by the following theorem.
\begin{theorem}
    The EDoF of the proposed correlated Rayleigh fading channel model with multiple scattering clusters is given by
    \begin{equation}
        \Psi_\mathrm{M} = \frac{\left(\sum\limits_{n = 1}^N\beta_n\right)^{\!2}}{\sum\limits_{c = 1}^CT_c + 2\sum\limits_{c = 2}^C\sum\limits_{c' = 1}^{c - 1}\eta_{cc'}\sqrt{T_cT_{c'}}}, \label{multi_EDoF}
    \end{equation}
    where $T_c$ and $\eta_{cc'}$ represent the intra-cluster and normalized inter-cluster contributions given by \eqref{T_c}, \eqref{eta_c}, respectively.
\end{theorem}
\begin{IEEEproof}
    The proof is given in Appendix D.
\end{IEEEproof}

We highlight that the normalized inter-cluster contribution $0 \leq \eta_{cc'} \leq 1$ is minimized when $\mathbf{R}_c$ and $\mathbf{R}_{c'}$ span orthogonal subspaces, and is maximized when $\mathbf{R}_c = a\mathbf{R}_{c'}$, where $a$ is a constant. As a result, additional scattering clusters contribute significantly to the EDoF only when their covariance matrices span orthogonal subspaces.
\begin{corollary}\label{cor1}
    If the cluster covariance matrices span orthogonal subspaces, i.e., $\eta_{cc'} = 0$. Then, for equal cluster powers and equal per cluster EDoF $\Psi_\mathrm{S}$, the multi-cluster EDoF is given by
    \begin{equation}
        \Psi_\mathrm{M} = C\Psi_\mathrm{S}.
    \end{equation}
\end{corollary}
Corollary \ref{cor1} presents the scenario where the maximum multi-cluster EDoF is attained for a given channel.

\section{Numerical Evaluation}\label{results}

In this section, we validate the derived analytical results through numerical simulations. In particular, we evaluate the spatial correlation matrices obtained from the proposed analytical model and compare them with the corresponding reference matrices computed via numerical integration to assess the approximation accuracy of the analytical model. The comparison focuses on the spectral characteristics of the correlation matrices, with particular emphasis on the dominant eigenvalues and eigenvectors.

The simulations consider a half-wavelength-spaced rectangular UPA with $N_H = 128$ horizontal antenna elements and $N_V = 32$ vertical antenna elements, resulting in a total of $N = 4096$ antennas. The BS array is positioned at a height of $h_\mathrm{BS} = 25\,\textrm{m}$. The standard deviation of the shadow fading is set to $\sigma_\mathrm{sf} = 6\,\textrm{dB}$, while the decorrelation distances for the sub-arrays and UEs are both set to $d_\mathrm{sub} = d_\mathrm{UE} = 50\,\textrm{m}$. The carrier frequency is chosen as $f_c = 3\,\textrm{GHz}$. 
The inverse power-law distance distribution is characterized by an exponent of $\alpha = 3$. These settings define the propagation environment and array configuration used throughout the numerical evaluation. For convenience, the main simulation parameters are summarized in Table \ref{param}. We would like to highlight that the simulation parameters, as well as the large-scale modeling choices extracted from the 3GPP standard \cite{3gpp38901} in previous sections, are used to exemplify the proposed analytical model; however, alternative configurations tailored to a specific propagation environment can also be readily adopted without affecting the main analytical contributions of this work.

To model the spatially non-stationary large-scale fading, we partition the entire UPA into $L = 16$ square sub-arrays, each comprising $16 \times 16$ antenna elements. With this configuration, the Fraunhofer array distance of an individual sub-array is $d_\mathrm{FA}^{\mathrm{sub}} = 25.6\,\textrm{m}$, which is approximately equal to the considered BS height, ensuring that all plausible UE locations are in the far-field region of each sub-array. In contrast, the Fraunhofer array distance of the full UPA is $d_\mathrm{FA} = 870.4\,\textrm{m}$, while the uniform power distance is $d_\mathrm{UP} = 13.2\,\textrm{m}$. These distances characterize the propagation regions and help distinguish the relevant near-field behaviors associated with the entire array or a given sub-array. The key near-field distance markers are summarized in Table \ref{imp_distances}.

\begin{table}
\begin{center}
\caption{Simulation parameters.}
\begin{tabular}{ |c|c| }
\hline
Number of BS antennas & $N = 4096$ \\
Number of sub-arrays $(16 \times 16 \textrm{ elements})$ & $L = 16$ \\
Standard deviation of shadow fading & $\sigma_\mathrm{sf} = 6\,$dB \\
Decorrelation distance of shadow fading & $d_\mathrm{sub} = d_\mathrm{UE} = 50\,\textrm{m}$ \\
Exponent of distance distribution & $\alpha = 3$ \\
BS height & $h_\mathrm{BS} = 25\,\textrm{m}$ \\
Carrier frequency & $f_c = 3\,$GHz \\
\hline
\end{tabular}
\label{param}
\end{center}
\end{table}
\begin{table}
\begin{center}
\caption{Near-field distance markers.}
\begin{tabular}{ |c|c|c| }
\hline
\textbf{Parameter} & \textbf{Full BS array} & \textbf{Sub-array} \\
\hline
Aperture length & $D = 6.6\,\textrm{m}$ & $D^\mathrm{sub} = 1.13\,\textrm{m}$ \\
Uniform power distance & $d_\mathrm{UP} = 13.2\,\textrm{m}$ & $d_\mathrm{UP}^\mathrm{sub} = 2.26\,\textrm{m}$ \\
Fraunhofer array distance & $d_\mathrm{FA} = 870.4\,\textrm{m}$ & $d_\mathrm{FA}^{\mathrm{sub}} = 25.6\,\textrm{m}$ \\
\hline
\end{tabular}
\label{imp_distances}
\end{center}
\vspace{-1em}
\end{table}

The chordal distance provides a measure of the dissimilarity between two matrices. To this end, we utilize the chordal distance between the dominant eigenspaces of the approximate spatial correlation matrix obtained from the derived closed-form expressions and the reference matrix computed through numerical integration of \eqref{R_nm}. Specifically, let $\mathbf{U}_1,\mathbf{U}_2 \in \mathbb{C}^{N \times p}$ denote unitary matrices whose columns correspond to the $p$ dominant eigenvectors of the respective spatial correlation matrices. The chordal distance between the subspaces spanned by $\mathbf{U}_1$ and $\mathbf{U}_2$ is defined as
\begin{equation}
    d_\mathrm{C}\left(\mathbf{U}_1,\mathbf{U}_2\right) = \norm{\mathbf{U}_1\mathbf{U}_1^H - \mathbf{U}_2\mathbf{U}_2^H}_F^2.
\end{equation}
The chordal distance between two unitary matrices can have a value of $0 \leq d_\mathrm{C} \leq 2p$. If $\mathbf{U}_1 = \mathbf{U}_2$, then $d_\mathrm{C}\left(\mathbf{U}_1,\mathbf{U}_2\right) = 0$. Instead, if $\mathbf{U}_1^H\mathbf{U}_2 = 0$, then $d_\mathrm{C}\left(\mathbf{U}_1,\mathbf{U}_2\right) = 2p$; which means that the smaller the chordal distance, the more similar the spanned dominant eigenspaces of the spatial correlation matrices. In all simulations, we selected the value of $p$ dominant eigenvectors, which cover $99\,$\% of the available power.

\subsection{Local Scattering Cluster}

For the local scattering model, the standard deviations of the azimuth and elevation spreads are set to $\sigma_\phi = 10\degree$ and $\sigma_\theta = 5\degree$, respectively. Regarding the distance-domain scattering distribution, we assume that the non-negligible scattering components are located within a distance interval of width $d_2-d_1 = 100\,\textrm{m}$ around the UE, with the minimum distance satisfying $d_1 \geq 10\,\textrm{m}$.

\begin{figure*}
\begin{minipage}[t]{0.33\textwidth}
  \includegraphics[width=\linewidth]{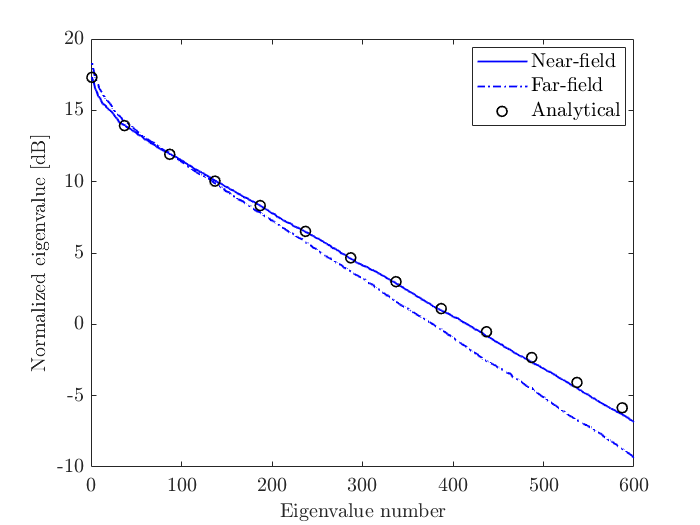}
  \subcaption{$\phi_o = 0\degree$, $\theta_o = 0\degree$.}
  \label{eigen1}
\end{minipage}%
\hfill 
\begin{minipage}[t]{0.33\textwidth}
  \includegraphics[width=\linewidth]{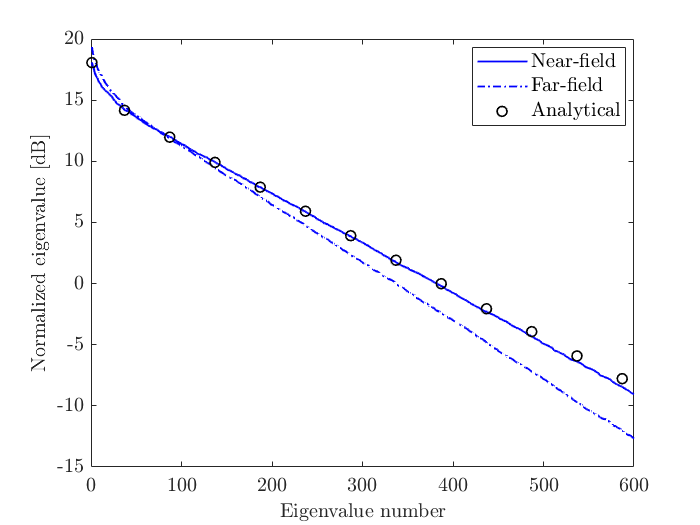}
  \subcaption{$\phi_o = 30\degree$, $\theta_o = 0\degree$.}
  \label{eigen2}
\end{minipage}%
\hfill
\begin{minipage}[t]{0.33\textwidth}
  \includegraphics[width=\linewidth]{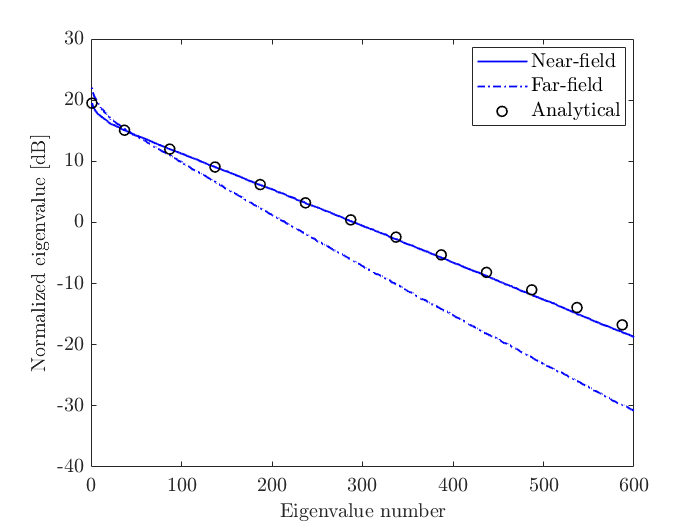}
  \subcaption{$\phi_o = 60\degree$, $\theta_o = 0\degree$.}
  \label{eigen3}
\end{minipage}%

\begin{minipage}[t]{0.33\textwidth}
  \includegraphics[width=\linewidth]{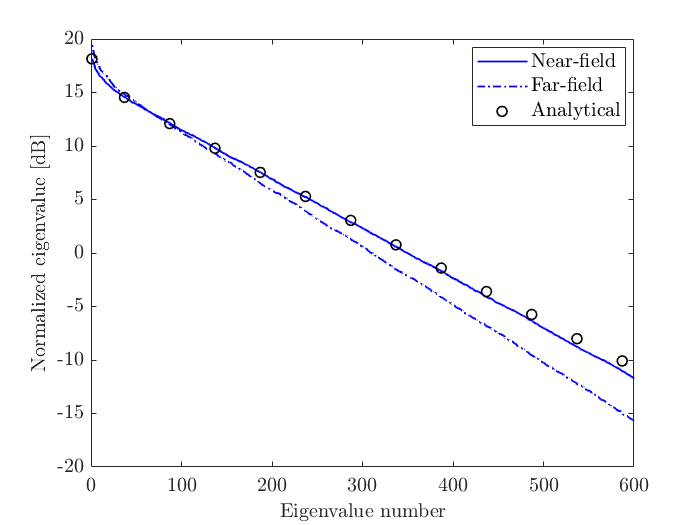}
  \subcaption{$\phi_o = 0\degree$, $\theta_o = -30\degree$.}
  \label{eigen4}
\end{minipage}%
\hfill 
\begin{minipage}[t]{0.33\textwidth}
  \includegraphics[width=\linewidth]{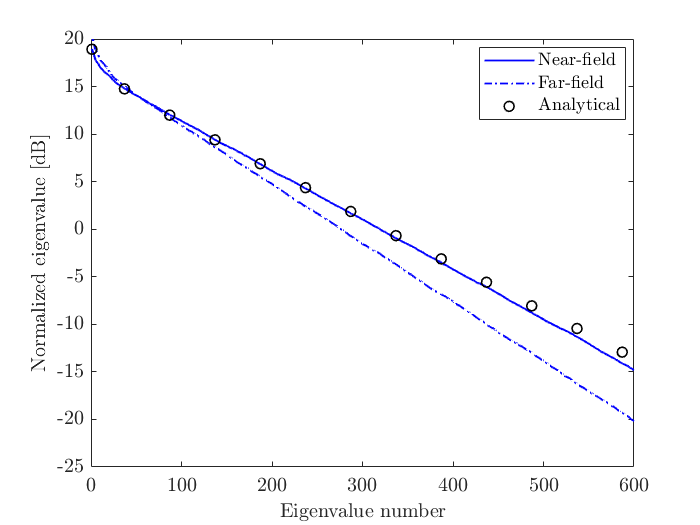}
  \subcaption{$\phi_o = 30\degree$, $\theta_o = -30\degree$.}
  \label{eigen5}
\end{minipage}%
\hfill
\begin{minipage}[t]{0.33\textwidth}
  \includegraphics[width=\linewidth]{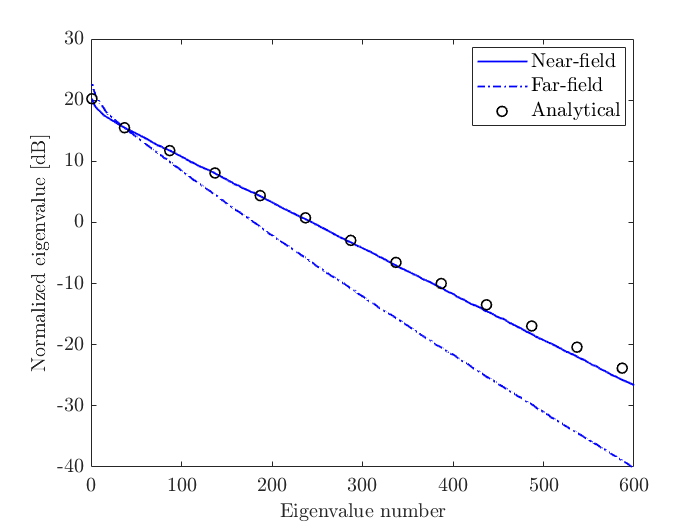}
  \subcaption{$\phi_o = 60\degree$, $\theta_o = -30\degree$.}
  \label{eigen6}
\end{minipage}%
\caption{Sorted eigenvalues of the spatial correlation matrix for near-field and far-field channel models.}
\label{eigen_all}
\end{figure*}

Fig.~\ref{eigen_all} plots the sorted eigenvalues of the analytical and numerical solutions of the near-field spatial correlation matrix for a UE placed at distance $r = 40\,\textrm{m}$ from the origin (the lower left corner of the BS UPA) with different nominal azimuth and elevation angles, representing broadside and non-broadside channels. In addition, the sorted eigenvalues of the UPW far-field channel are shown for comparison. It is clear that the derived closed-form analytical channel model closely matches the exact numerical evaluation in terms of the energy distribution of the dominant eigenvalues. Moreover, it can be seen that a sharper decay in the strength of the eigenvalues is evident for non-broadside channels compared to broadside channels.
Furthermore, all scenarios manifest a significant rightward shift in the near-field curves, indicating a pronounced energy-spreading effect of near-field propagation paths compared with their far-field counterparts and highlighting the discrepancy between the two propagation models. Consequently, near-field propagation yields a higher effective rank of the spatial correlation matrix, with this increase being particularly evident in the non-broadside scenario. These findings confirm that, in the considered NLoS environment, near-field propagation provides greater spatial diversity and degrees of freedom than far-field propagation.

\begin{figure*}
\begin{minipage}[t]{0.33\textwidth}
  \includegraphics[width=\linewidth]{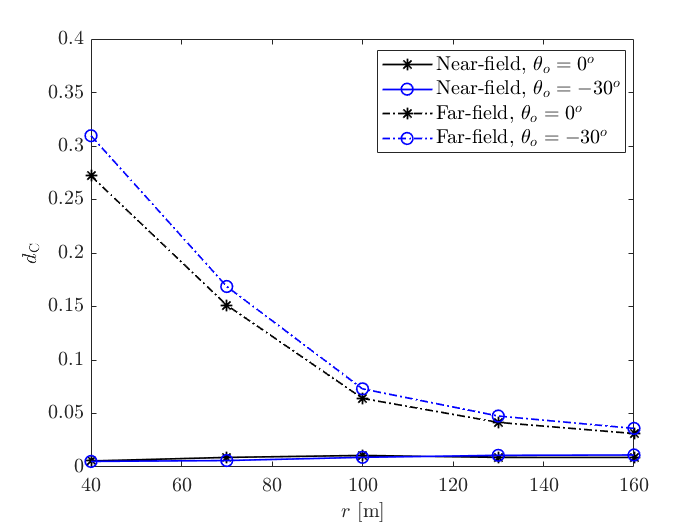}
  \subcaption{$\phi_o = 0\degree$.}
  \label{chordal1}
\end{minipage}%
\hfill 
\begin{minipage}[t]{0.33\textwidth}
  \includegraphics[width=\linewidth]{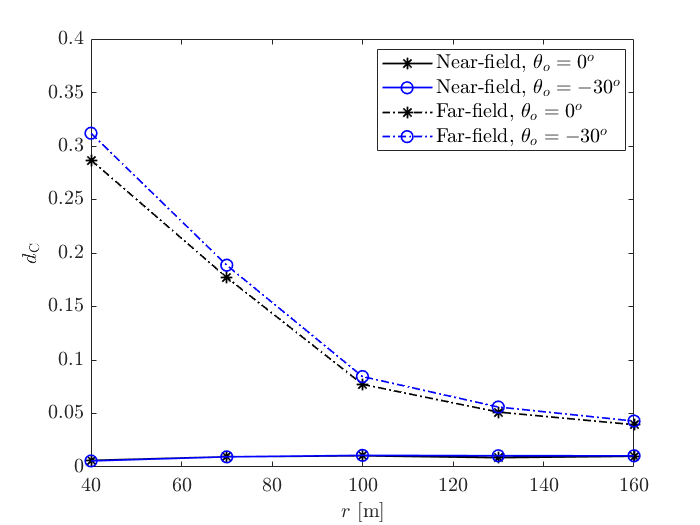}
  \subcaption{$\phi_o = 30\degree$.}
  \label{chordal2}
\end{minipage}%
\hfill
\begin{minipage}[t]{0.33\textwidth}
  \includegraphics[width=\linewidth]{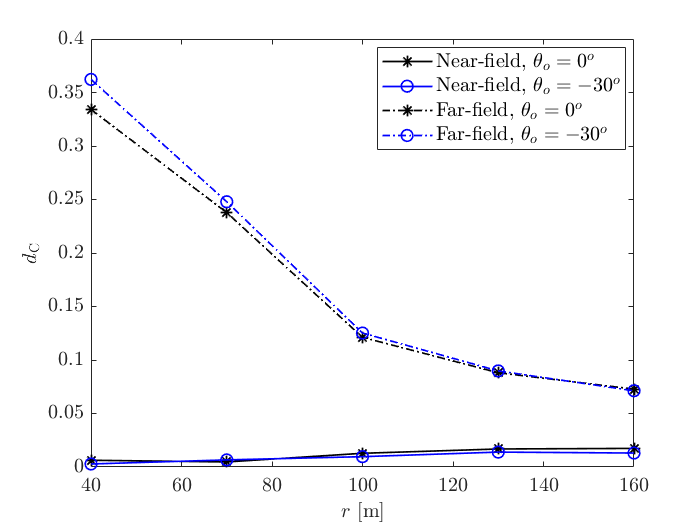}
  \subcaption{$\phi_o = 60\degree$.}
  \label{chordal3}
\end{minipage}%
\caption{Normalized chordal distance to the dominant eigenspace of the numerical spatial correlation matrix.}
\label{chordal_all}
\end{figure*}

In Fig.~\ref{chordal_all}, we plot the normalized chordal distance between the dominant eigenspace of the exact numerical evaluation of the spatial correlation matrix and its corresponding closed-form near-field analytical model against the UE distance $r$ for various nominal azimuth and elevation angles. The results show that the derived analytical model accurately mirrors the dominant eigenspace of the numerical evaluation, even for non-broadside channels, with a maximum deviation of around $1.6\,$\% in the normalized chordal distance. 
Moreover, a significant mismatch between the eigenspaces of the UPW far-field model and the numerical near-field model is seen for all simulated nominal azimuth and elevation angles, especially for smaller distances where the non-linear phase term of the near-field USW model is non-negligible. Specifically, for propagation distances below $d_\mathrm{FA}/10$, the apparent phase variations associated with near-field propagation become increasingly significant, which conforms with the findings in \cite{bjornson2021primer} that characterize the region in which strong near-field effects arise in LoS scenarios. In this region, the far-field approximation fails to accurately capture the dominant eigenspace of the corresponding near-field spatial correlation matrix. This limitation highlights the need for the proposed near-field channel model for accurate performance evaluation of communication systems operating in the near-field region. It is also particularly vital for the design of near-field codebook-based precoding, where the precoding codebook generally exploits the structure of the dominant eigenspace of the channel.

\begin{figure*}
\begin{minipage}[t]{0.33\textwidth}
  \includegraphics[width=\linewidth]{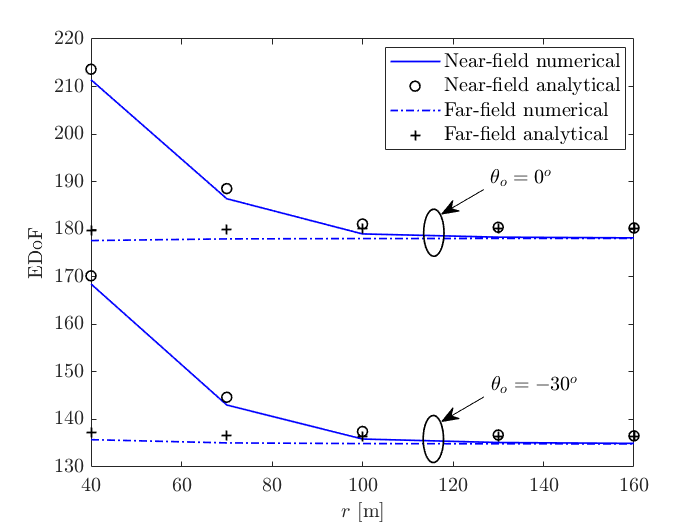}
  \subcaption{$\phi_o = 0\degree$.}
  \label{edof1}
\end{minipage}%
\hfill 
\begin{minipage}[t]{0.33\textwidth}
  \includegraphics[width=\linewidth]{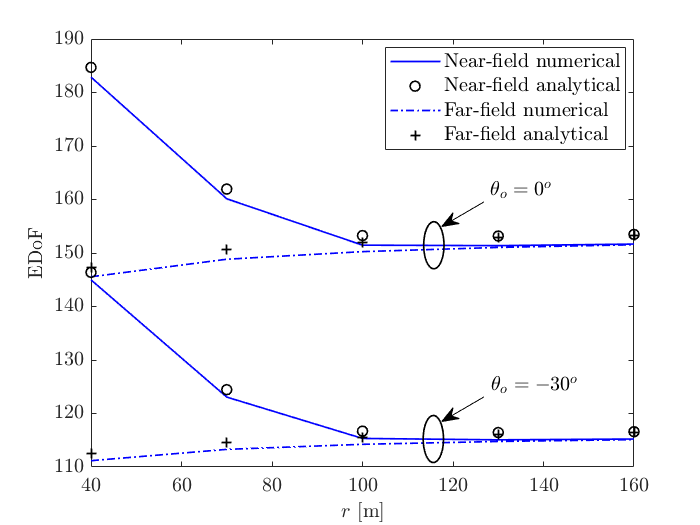}
  \subcaption{$\phi_o = 30\degree$.}
  \label{edof2}
\end{minipage}%
\hfill
\begin{minipage}[t]{0.33\textwidth}
  \includegraphics[width=\linewidth]{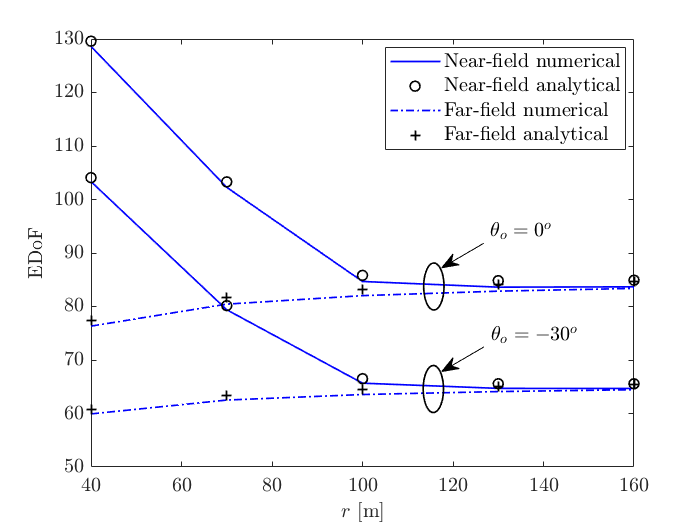}
  \subcaption{$\phi_o = 60\degree$.}
  \label{edof3}
\end{minipage}%
\caption{EDoF performance of near-field and far-field channels for different azimuth and elevation angles.}
\label{edof_all}
\end{figure*}

Fig.~\ref{edof_all} plots the EDoF of the proposed near-field numerical and analytical channel models, and compare them against their far-field counterparts for different nominal azimuth and elevation angles. The figure verifies the accuracy of the proposed analytical near-field model compared to its numerical counterpart, where the EDoF mismatch between the two models is only between $1.0$-$1.2\,$\% in all simulated scenarios. Additionally, the results show an explicit trend of higher EDoF for broadside channels over non-broadside channels for both near-field and far-field models. For example, the case of $\{\phi_o, \theta_o\} = \{0\degree ,0\degree\}$ provides an increase in the EDoF of the near-field model of about $51\,$\% and $82\,$\% compared to $\{\phi_o, \theta_o\} = \{30\degree ,-30\degree\}$ and $\{\phi_o, \theta_o\} = \{60\degree ,0\degree\}$ at distance $r = 70\,\textrm{m}$, respectively.
Again, particularly for distances below $d_\mathrm{FA}/10$, a clear mismatch of the EDoF performance of near-field and far-field channel models is visible. This mismatch reaches up to $71\,$\% for the simulated non-broadside channel with $\{\phi_o, \theta_o\} = \{60\degree ,-30\degree\}$ at distance $r = 40\,\textrm{m}$. As the distance increases, the distinct effects of near-field propagation decrease and the EDoF of the near-field model approaches that of the far-field model in all simulated scenarios.

We would like to emphasize that comparing the EDoF obtained from the closed-form analytical correlation model with that obtained from the numerical evaluation also assesses whether the adopted approximation preserves the overall eigenvalue distribution. Since the EDoF depends on both the first- and second-order eigenvalue moments, it provides a representative measure of spatial diversity, in addition to the comparison of individual dominant or weak eigenvalues alone.

\begin{figure}
\centering
\includegraphics[scale=0.45]{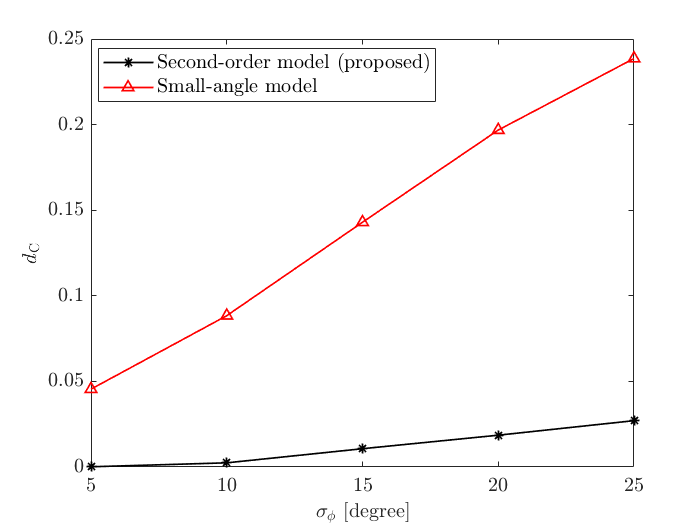}
\caption{Normalized chordal distance of the second-order and small-angle approximation models to the dominant eigenspace of the numerical spatial correlation matrix.}
\label{chordal_vs_ASD}
\end{figure}

\begin{figure}
\centering
\includegraphics[scale=0.45]{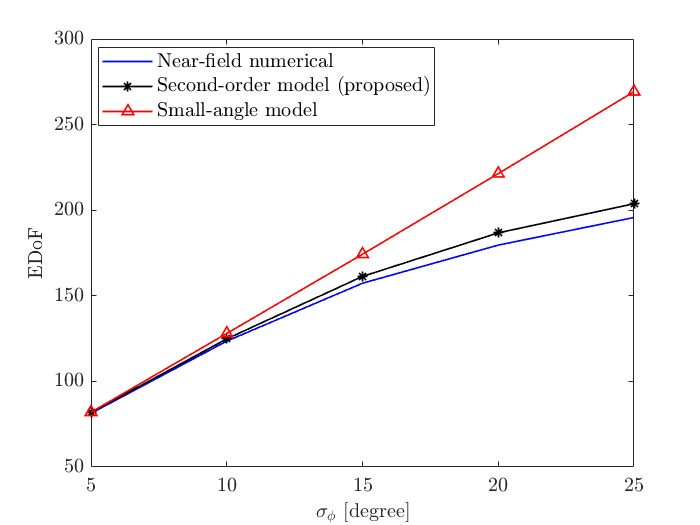}
\caption{EDoF performance of the second-order and small-angle approximation models.}
\label{edof_vs_ASD}
\end{figure}

Fig.~\ref{chordal_vs_ASD} shows the normalized chordal distance between the dominant eigenspaces of the numerical spatial correlation matrix and the derived analytical model against the azimuth ASD $\sigma_\phi$ for $\phi_o = 60\degree$, which can have values in the range $[0, 1]$. Additionally, the figure presents the normalized chordal distance between the dominant eigenspaces of the numerical spatial correlation matrix and the near-field channel model that utilizes the classical small-angle approximation to approximate the phase term, such as in \cite{demir2022is}, resulting in a first-order Taylor approximation plus an additional mixed term between the azimuth and elevation angles. The results show a significantly higher chordal distance of the small-angle approximation model compared to the proposed second-order model in the non-broadside channel case. In Fig.~\ref{edof_vs_ASD}, the EDoF of the numerical spatial correlation matrix, the proposed second-order model and the small-angle approximation model are presented for the same nominal azimuth angle. The figure further verifies the accuracy of the proposed model relative to legacy models in this non-broadside channel scenario, where the conventional small-angle approximation model results in severe EDoF mismatch when compared to the numerical evaluation of the correlation matrix for larger values of the azimuth ASD. On the other hand, the proposed model maintains reasonable accuracy for the relatively larger azimuth ASDs with only around $4\,$\% EDoF mismatch to the numerical evaluation at $\sigma_\phi = 25\degree$.
These results demonstrate that the proposed analytical channel model is able to uphold high accuracy even for non-broadside propagation conditions, thereby addressing a limitation commonly encountered in existing models, whose accuracy tends to deteriorate in such scenarios. For broadside channels, both models retain high accuracy that is similar to that of the proposed second-order model in the non-broadside channel case.


The derived analytical model achieves an average runtime reduction of $99.5\,$\% relative to its numerical integration-based counterpart. This enormous improvement enables the computation of the large spatial correlation matrix $\mathbf{R} \in \mathbb{C}^{4096 \times 4096}$ in only $22$ seconds, compared with approximately $70$ minutes using numerical integration. Such computational efficiency is particularly valuable for performance evaluation and algorithm development in XL-MIMO systems, where large-dimensional spatial correlation matrices must be computed repeatedly. To ensure a fair comparison, all simulations are conducted on the same hardware, equipped with a 4-core Intel(R) Core i5-10310U CPU operating at a base frequency of $1.7\,\textrm{GHz}$ and a maximum turbo frequency of $4.4\,\textrm{GHz}$. All implementations are developed and executed in MATLAB.

\subsection{Multiple Scattering Clusters}

In this subsection, we corroborate the derived analytical results with numerical simulations for the scenario with multiple scattering clusters. We utilize nominal azimuth and elevation angles for the UE of $\phi_o = 0\degree$ and $\theta_o = -10\degree$, respectively. Moreover, the per-cluster azimuth and elevation ASDs are set to $\sigma_\phi = 5\degree$ and $\sigma_\theta = 3\degree$, respectively, whereas the distance-domain scattering distribution presumes non-negligible scattering components are located within a distance interval of width $d_2-d_1 = 50\,\textrm{m}$ around the cluster center, with the minimum distance satisfying $d_1 \geq 10\,\textrm{m}$. The unnormalized cluster powers follow an independent log-normal distribution for each sub-array with a standard deviation of $3\,$dB, which is inline with \cite{3gpp38901}. The cluster powers are then normalized for each sub-array as per \eqref{zeta_c}, to satisfy the total channel power that is provided by the large-scale fading model. The number of clusters is set to $C = 4$, in accordance with \cite{tian2025mid,miao2023sub,wang2017spatial} for the sub-6 GHz band. The locations of the clusters are determined similar to the COST 2100 MIMO channel model \cite{liu2012cost}, with Gaussian angular rotation added to the nominal azimuth angle, and radial distance drawn from an exponential distribution for the simulated macrocellular scenario. We highlight that other distributions fitting to a specific propagation environment can be adopted with no change to the main analytical contributions of the paper.

\begin{figure*}
\begin{minipage}[t]{0.33\textwidth}
  \includegraphics[width=\linewidth]{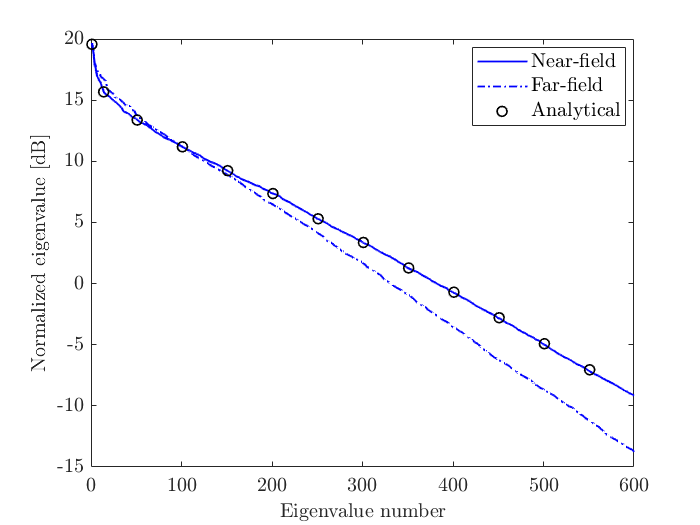}
  \subcaption{Sorted eigenvalues, $r = 40\,\textrm{m}$.}
  \label{sorted_eigenvalues_MSC}
\end{minipage}%
\hfill 
\begin{minipage}[t]{0.33\textwidth}
  \includegraphics[width=\linewidth]{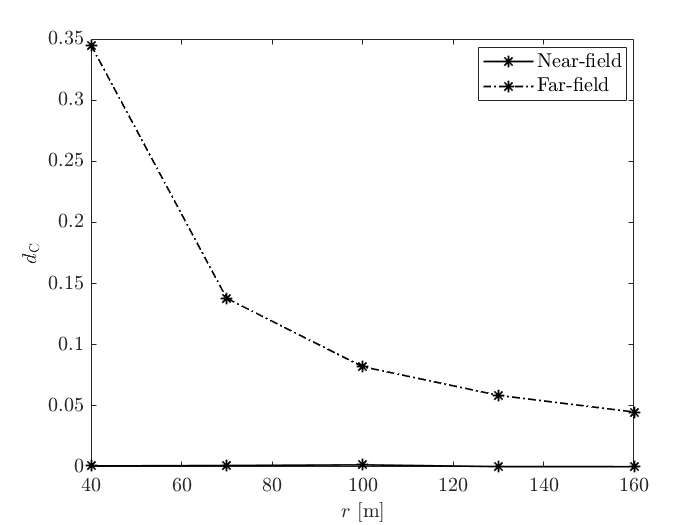}
  \subcaption{Normalized chordal distance.}
  \label{chordal_MSC}
\end{minipage}%
\hfill
\begin{minipage}[t]{0.33\textwidth}
  \includegraphics[width=\linewidth]{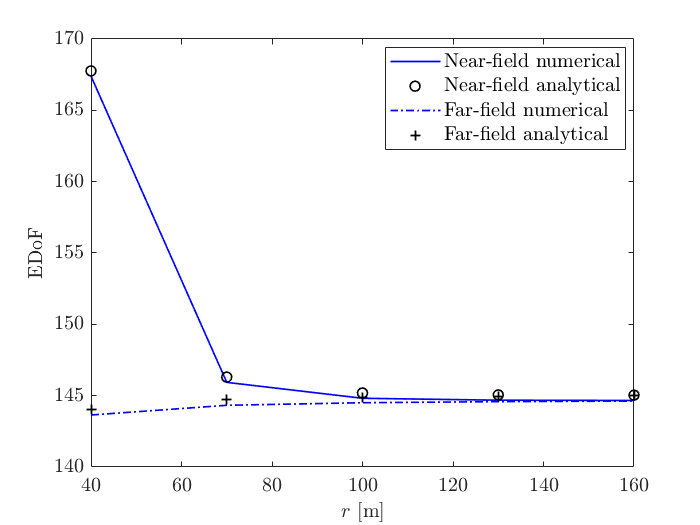}
  \subcaption{EDoF.}
  \label{edof_MSC}
\end{minipage}%
\caption{Performance evaluation of near-field and far-field channels with multiple scattering clusters.}
\label{MSC_figs}
\end{figure*}

Fig.~\ref{MSC_figs} plots different performance metrics for near-field and far-field channels with multiple scattering clusters. Figs.~\ref{sorted_eigenvalues_MSC} and \ref{chordal_MSC} show that the derived near-field analytical channel model matches tightly with the numerical evaluation in terms of both the strength of the dominant eigenvalues and the dominant eigenspace of the numerical spatial correlation matrix. The deviation of the closed-form analytical model from the numerical evaluation is slightly lower compared to the local scattering cluster case, which is attributed to the smaller per cluster azimuth and elevation ASDs. This suggests that the proposed model can be utilized with propagation environments involving multiple relatively small scattering clusters. In Fig.~\ref{edof_MSC}, the EDoF of the near-field and far-field models is presented. The results verify that the numerical and closed-form EDoF evaluations closely match. Compared to the case of local scattering, a lower yet considerable increase in the EDoF of about $16.5\,$\% is seen for the near-field model over the far-field model at $r = 40\,\textrm{m}$. As before, this increase becomes smaller as the distance increases, and the near-field EDoF approaches that of the far-field model for $r > d_\mathrm{FA}/10$.

It is worth noting that the proposed analytical channel model is not limited to the simulated array geometry and other selected channel parameters, which are used only as an example to showcase the model accuracy. We have performed other simulations and similar results and conclusions hold under different array geometries and parameter settings.

\section{Conclusions}\label{conc}

In this paper, we have focused on near-field NLoS propagation, which has received limited attention in the current literature.
We have developed an analytical near-field channel model that admits closed-form expressions and numerically validated its accuracy. The proposed model captures the essential structural characteristics of near-field propagation while substantially reducing computational complexity compared with its exact numerical counterpart, resulting in orders-of-magnitude improvements in runtime. This computational advantage makes the model particularly suitable for transmission strategy design, capacity analysis, and large-scale system-level performance evaluation.
Furthermore, we have demonstrated the importance of incorporating near-field effects when modeling NLoS Rayleigh fading channels, for which conventional far-field assumptions fail to accurately characterize the dominant propagation features over a substantial range of distances. Our analysis indicates that the large apertures of XL-MIMO arrays will cause a considerable portion of future mobile communication scenarios to operate in the near-field regime rather than the far-field regime, even at sub-$6\,\textrm{GHz}$ frequencies.

\section*{Appendix A\\Solution to $I_1^{nm}$}

First, we utilize the substitution $x = jd_N^{nm}/r \Rightarrow dr = -(jd_N^{nm}/x^2)dx$ to reformulate the integral in the standard form of the gamma function. The integral $I_1^{nm}$ can then be rewritten with limits $x_1 = jd_N^{nm}/d_1$ and $x_2 = jd_N^{nm}/d_2$ as
\begin{equation}
\begin{split}
    I_1^{nm} &= -\int\limits_{x_1}^{x_2}\left(\frac{x}{jd_N^{nm}}\right)^{\alpha}e^{-x}\left(\frac{jd_N^{nm}}{x^2}\right)dx \\
    &= -\frac{1}{\left(jd_N^{nm}\right)^{\alpha - 1}}\int\limits_{x_1}^{x_2}x^{\alpha - 2}e^{-x}dx.
\end{split}
\end{equation}
For non-integer values of $\alpha$, the integral can only be evaluated in closed-form in terms of the lower incomplete gamma function $\gamma(\cdot, \cdot)$ as
\begin{equation}
    I_1^{nm} = \frac{\gamma(\alpha - 1, x_1) - \gamma(\alpha - 1, x_2)}{(jd_N^{nm})^{\alpha - 1}}.
\end{equation}
Note that the incomplete gamma function can be quickly and easily computed by standard math packages.
For integer values of $\alpha$, the integral can be solved using integration by parts in $\alpha - 1$ steps, resulting in the following closed-form expression:
\begin{equation}
\begin{split}
    I_1^{nm} &= \sum_{i = 0}^{\alpha - 2}\frac{\left(\alpha - 2\right)!}{\left(jd_N^{nm}\right)^{\alpha - 1}\left(\alpha - 2 - i\right)!}x^{\alpha - 2 - i}e^{-x}\biggr|_{x_1}^{x_2} \\
    &= \sum_{q = 0}^{\alpha - 2}\frac{\left(\alpha - 2\right)!}{\left(jd_N^{nm}\right)^{\alpha - 1 - q}q!}r^{-q}e^{-jd_N^{nm}/r}\biggr|_{d_1}^{d_2},
\end{split}
\end{equation}
where the second line substitutes $x = jd_N^{nm}/r$ and performs a change in the summation index with $q = \alpha - 2 - i$.

\section*{Appendix B\\Solution to $I_2^{nm}$}

Let the phase term in the angular-domain integral be denoted as $G_{nm}\left(\phi_s, \theta_s\right) = d_H^{nm}\cos(\theta_o + \theta_s)\sin(\phi_o + \phi_s) + d_V^{nm}\sin(\theta_o + \theta_s)$. Assuming small ASDs, $\sigma_\phi$, $\sigma_\theta \ll 1$ radians, around the nominal azimuth and elevation angles, respectively, and using the definitions provided in \eqref{defs1}-\eqref{defs2}, we perform the following second-order Taylor approximation
\begin{align}
    G_{nm}\left(\phi_s, \theta_s\right) &\approx V_{nm} + W_{nm}\phi_s + X_{nm}\phi_s\theta_s + Y_{nm}\theta_s \notag\\
    &\hspace{1em}+ \frac{Z_{nm}}{2}\phi_s^2 - \frac{V_{nm}}{2}\theta_s^2.
\end{align}
Define the covariance matrix of the angular deviation vector as
\begin{equation}
    \boldsymbol{\Sigma} =
    \begin{bmatrix}
    \sigma_\phi^2 & 0\\
    0 & \sigma_\theta^2
    \end{bmatrix}
    .
\end{equation}
The angular-domain integral $I_2$ can be compactly written in matrix form using the second-order approximation of the phase term as
\begin{align}
    I_2^{nm} &\approx \frac{1}{2\pi\sigma_\phi\sigma_\theta}\int\limits_{-\infty}^\infty\int\limits_{-\infty}^\infty e^{-\frac{\phi_s^2}{2\sigma_\phi^2} -\frac{\theta_s^2}{2\sigma_\theta^2}} \notag\\
    &\hspace{-8pt}\times e^{j\left(V_{nm} + W_{nm}\phi_s + X_{nm}\phi_s\theta_s + Y_{nm}\theta_s + \frac{Z_{nm}}{2}\phi_s^2 - \frac{V_{nm}}{2}\theta_s^2\right)}d\phi_sd\theta_s \notag\\
    &= \frac{e^{jV_{nm}}}{2\pi\sigma_\phi\sigma_\theta}\int_{\mathbb{R}^2}e^{-\frac{1}{2}\boldsymbol{\xi}^T\boldsymbol{\Sigma}^{-1}\boldsymbol{\xi} + j\mathbf{l}_{nm}^T\boldsymbol{\xi} + \frac{j}{2}\boldsymbol{\xi}^T\mathbf{Q}_{nm}\boldsymbol{\xi}} d\boldsymbol{\xi},
\end{align}
where 
    \[
    \boldsymbol{\xi} = 
    \begin{bmatrix}
    \phi_s\\
    \theta_s
    \end{bmatrix}
    ,\quad
    \mathbf{l}_{nm} = 
    \begin{bmatrix}
    W_{nm}\\
    Y_{nm}
    \end{bmatrix}
    ,\quad
    \mathbf{Q}_{nm} =
    \begin{bmatrix}
    Z_{nm} & X_{nm}\\
    X_{nm} & -V_{nm}
    \end{bmatrix}
    .\]
Using the result of the standard multidimensional Gaussian integral
\begin{equation}
    \int_{\mathbb{R}^2}e^{-\frac{1}{2}\boldsymbol{\xi}^T\mathbf{P}_{nm}\boldsymbol{\xi} + j\mathbf{l}_{nm}^T\boldsymbol{\xi}} d\boldsymbol{\xi} = \frac{2\pi}{\sqrt{\textrm{det}\left(\mathbf{P}_{nm}\right)}}e^{-\frac{1}{2}\mathbf{l}_{nm}^T\mathbf{P}_{nm}^{-1}\mathbf{l}_{nm}}
\end{equation}
with $\mathbf{P}_{nm} = \boldsymbol{\Sigma}^{-1} - j\mathbf{Q}_{nm} = \boldsymbol{\Sigma}^{-1}\left(\mathbf{I}_2 - j\boldsymbol{\Sigma}\mathbf{Q}_{nm}\right)$, the closed-form expression for $I_2$ is given by
\begin{equation}
    I_2^{nm} \approx \frac{e^{jV_{nm}}}{\sqrt{\textrm{det}\left(\mathbf{I}_2 - j\boldsymbol{\Sigma}\mathbf{Q}_{nm}\right)}}e^{-\frac{1}{2}\mathbf{l}_{nm}^T\left(\mathbf{I}_2 - j\boldsymbol{\Sigma}\mathbf{Q}_{nm}\right)^{-1}\boldsymbol{\Sigma}\mathbf{l}_{nm}}.
\end{equation}
Expanding the determinant and matrix inverse, and simplifying the expression leads to \eqref{I2}, which completes the proof.

\section*{Appendix C\\Proof of Theorem 1}

Since $d_H^{kn} = -d_H^{nk}$, $d_V^{kn} = -d_V^{nk}$ and $d_N^{kn} = -d_N^{nk}$, then $V_{kn} = -V_{nk}$, $W_{kn} = -W_{nk}$, $X_{kn} = -X_{nk}$, $Y_{kn} = -Y_{nk}$, and $Z_{kn} = -Z_{nk}$. Consequently, we have $I_1^{kn} = (I_1^{nk})^*$, where we have also utilized that $\gamma(x, jd) = \gamma^*(x, -jd)$. Let $\Xi_{nk} = I_1^{nk}I_1^{kn}$, then for non-integer $\alpha$ we have
\begin{equation}
    \Xi_{nk} = \frac{\left|\gamma(\alpha - 1, jd_N^{nk}/d_1) - \gamma(\alpha - 1, jd_N^{nk}/d_2)\right|^2}{(d_N^{nk})^{2(\alpha - 1)}}. \label{xi_int_alpha}
\end{equation}

As for the case of integer $\alpha$, define $\tau = d_N^{nk}\left(\frac{1}{d_1} - \frac{1}{d_2}\right)$ and $\delta_{qi} = \frac{\pi}{2}(i-q)$. Hence, the expression for $\Xi_{nk}$ can be explicitly written out in closed-form as
\begin{align}
    &\Xi_{nk} = \sum\limits_{q = 0}^{\alpha - 2}\sum\limits_{i = 0}^{\alpha - 2} \frac{\left[\left(\alpha - 2\right)!\right]^2e^{-j\delta_{qi}}}{\left(d_N^{nk}\right)^{2\alpha - 2 - q - i}q!i!} \notag\\
    & \hspace{0.5em}\times\!\left(d_2^{-q}e^{-j\frac{d_N^{nk}}{d_2}} - d_1^{-q}e^{-j\frac{d_N^{nk}}{d_1}}\right)\!\left(d_2^{-i}e^{j\frac{d_N^{nk}}{d_2}} - d_1^{-i}e^{j\frac{d_N^{nk}}{d_1}}\right) \notag\\
    &\hspace{0.5em}= \sum\limits_{q = 0}^{\alpha - 2}\sum\limits_{i = 0}^{\alpha - 2} \frac{\left[\left(\alpha - 2\right)!\right]^2e^{-j\delta_{qi}}}{\left(d_N^{nk}\right)^{2\alpha - 2 - q - i}q!i!}\biggl[d_2^{-(q+i)} + d_1^{-(q+i)} \notag\\
    &\hspace{5em} - d_2^{-q}d_1^{-i}e^{j\tau} - d_1^{-q}d_2^{-i}e^{-j\tau}\biggr]. \notag\\
    &\hspace{0.5em}= \sum\limits_{q = 0}^{\alpha - 2}\sum\limits_{i = 0}^{\alpha - 2} \frac{\left[\left(\alpha - 2\right)!\right]^2}{\left(d_N^{nk}\right)^{2\alpha - 2 - q - i}q!i!} \notag\\
    & \hspace{1.5em}\times\!\biggl[\left(d_2^{-(q+i)} + d_1^{-(q+i)}\right)\cos(\delta_{qi}) \notag\\
    &\hspace{2.7em} - d_2^{-q}d_1^{-i}\cos(\tau - \delta_{qi}) - d_1^{-q}d_2^{-i}\cos(\tau + \delta_{qi})\biggr], \label{xi_non-int_alpha}
\end{align}
where the last equality is due to the fact that the imaginary parts of the terms with $q$ and $i$ interchanged cancel out.

As for $I_2^{kn}$, we have
\begin{equation}
\begin{split}
    I_2^{kn} \approx \frac{e^{jV_{kn}}}{\sqrt{B_{kn}}}e^{- \frac{A_{kn}}{2B_{kn}}} = \frac{e^{-jV_{nk}}}{\sqrt{B_{nk}^*}}e^{- \frac{A_{nk}^*}{2B_{nk}^*}}.
\end{split}
\end{equation}
Moreover, the large-scale fading coefficient associated with antennas $k$ and $n$ is denoted as $L_{kn} = L_{nk} = \sqrt{\beta_n\beta_k}$. Hence, we get
\begin{equation}
\begin{split}
    &\hspace{-5pt}\textrm{tr}\left(\mathbf{R}^2\right) = \sum_{n = 1}^N\sum_{k = 1}^N\left[\mathbf{R}\right]_{nk}\left[\mathbf{R}\right]_{kn} \\
    &\hspace{10pt}= C_\alpha^2 \sum_{n = 1}^N\sum_{k = 1}^N\frac{L_{nk}^2\Xi_{nk}}{|B_{nk}|}e^{-\frac{1}{2}\left(\frac{A_{nk}}{B_{nk}} + \frac{A_{nk}^*}{B_{nk}^*}\right)} \\
    &\hspace{10pt}= \sum_{n = 1}^NL_{nn}^2 + 2C_\alpha^2\sum_{n = 2}^N\sum_{k = 1}^{n-1}\frac{L_{nk}^2\Xi_{nk}}{|B_{nk}|}e^{-\Re\left(\frac{A_{nk}}{B_{nk}}\right)},
\end{split}
\end{equation}
where the last equality is due to the fact that the summand is symmetric, and $C_\alpha I_1^{nn} = I_2^{nn} = 1$. Note that all complex exponentials are eliminated from the expression above. In addition, it is straightforward to obtain that
\begin{equation}
    \textrm{tr}(\mathbf{R})^2 = \textrm{tr}(\mathbf{D}_\beta)^2 = \left(\sum_{n = 1}^NL_{nn}\right)^{\!2} = \left(\sum_{n = 1}^N\beta_n\right)^{\!2}.
\end{equation}
The closed-form EDoF expression can then be written as \eqref{EDOF}, which completes the proof.

\section*{Appendix D\\Proof of Theorem 2}

With a slight abuse of notation, let $\zeta_{c,n}$ denote the normalized power contribution of cluster $c$ observed by antenna $n$. Hence, the denominator of the EDoF in the case of multiple scattering clusters becomes
\begin{equation}
\begin{split}
    \textrm{tr}\left(\mathbf{R}^2\right) &= \textrm{tr}\!\left[\left(\sum\limits_{c = 1}^C\mathbf{R}_c\right)\!\left(\sum\limits_{c' = 1}^C\mathbf{R}_{c'}\right)\right] \\
    &= \sum\limits_{c = 1}^C\textrm{tr}\left(\mathbf{R}_c^2\right) + \sum\limits_{c = 1}^C\sum\limits_{\substack{c' = 1\\c' \neq c}}^C\textrm{tr}\left(\mathbf{R}_c\mathbf{R}_{c'}\right) \\
    &= \sum\limits_{c = 1}^CT_c + 2\sum\limits_{c = 2}^C\sum\limits_{c' = 1}^{c - 1}\eta_{cc'}\sqrt{T_cT_{c'}}, \label{tr_R2}
\end{split}
\end{equation}
where
\begin{align}
    &T_c = \sum\limits_{n = 1}^N\zeta_{c,n}^2\beta_n^2 + 2C_\alpha^2\sum\limits_{n = 2}^N\sum\limits_{k = 1}^{n-1}\frac{\zeta_{c,n}\zeta_{c,k}\beta_n\beta_k\Xi_{nk}}{|B_{nk}|}e^{-\Re\left(\frac{A_{nk}}{B_{nk}}\right)}, \label{T_c}\\
    &\eta_{cc'} = \frac{\textrm{tr}\left(\mathbf{R}_c\mathbf{R}_{c'}\right)}{\sqrt{T_cT_{c'}}}. \label{eta_c}
\end{align}
Note that $T_c, \forall c$ is computed in a similar manner to the single-cluster case, with the addition of the normalized power contribution factor of each cluster.

Moreover, the total average channel power is given by
\begin{equation}
\begin{split}
    \textrm{tr}\left(\mathbf{R}\right) &= \textrm{tr}\!\left(\sum_{c = 1}^C\mathbf{D}_c^{\frac{1}{2}}\mathbf{R}_{\mathrm{ss}, c}\mathbf{D}_c^{\frac{1}{2}}\right) \\
    &= \sum_{c = 1}^C\textrm{tr}\!\left(\mathbf{D}_c^{\frac{1}{2}}\mathbf{R}_{\mathrm{ss}, c}\mathbf{D}_c^{\frac{1}{2}}\right) \\
    &= \sum_{c = 1}^C\textrm{tr}\left(\mathbf{D}_c\mathbf{R}_{\mathrm{ss}, c}\right) = \sum_{c = 1}^C\textrm{tr}\left(\mathbf{D}_c\right) = \textrm{tr}\left(\mathbf{D}_\beta\right) = \sum\limits_{n = 1}^N\beta_n. \label{tr_R}
\end{split}
\end{equation}
Using \eqref{tr_R2}-\eqref{tr_R}, the multi-cluster EDoF can be written as \eqref{multi_EDoF}, which completes the proof.

\section*{References}
\renewcommand{\refname}{ \vspace{-\baselineskip}\vspace{-1.1mm} }
\bibliographystyle{ieeetr}
\bibliography{papercites}

\end{document}